\PassOptionsToPackage{numbers,square,comma,sort&compress}{natbib}
\documentclass[unnumsec,webpdf,modern,large]{oup-authoring-template}

\graphicspath{{Fig/}}
\newcommand{\societylogo}{}

\theoremstyle{thmstyleone}%
\theoremstyle{thmstyletwo}%
\theoremstyle{thmstylethree}%

\begin{document}

\journaltitle{Europhysics Letters}
\DOI{DOI added during production}
\copyrightyear{YEAR}
\pubyear{YEAR}
\vol{XX}
\issue{x}
\access{Published: Date added during production}

\firstpage{1}

\title[Short Article Title]{Stationary Invariants of Perturbed Markov Networks}

\author[1,2,$\ast$]{Kristian Blom\ORCID{0000-0001-6582-8448}}
\author[1,2,3]{Uwe Thiele\ORCID{0000-0001-7989-9271}}

\address[1]{\orgdiv{Institute of Theoretical Physics}, \orgname{University of M\"unster}, \orgaddress{\street{Wilhelm-Klemm-Str.\ 9}, \postcode{48149}, \state{M\"unster}, \country{Germany}}}
\address[2]{\orgdiv{Center for Data Science and Complexity (CDSC)}, \orgname{University of M\"{u}nster}, \orgaddress{\street{Corrensstrasse 2}, \postcode{48149}, \state{M\"{u}nster}, \country{Germany}}}
\address[3]{\orgdiv{Center for Multiscale Theory and Computation (CMTC)}, \orgname{University of M\"unster}, \orgaddress{\street{Corrensstr.\ 40}, \postcode{48149}, \state{M\"unster}, \country{Germany}}}

\corresp[$\ast$]{Kristian Blom. \href{kristian.blom@uni-muenster.de}{kristian.blom@uni-muenster.de}}

\received{Date}{12}{2026}
\revised{Date}{0}{Year}
\accepted{Date}{0}{Year}

\abstract{Changes in concentration, temperature, or load can simultaneously alter several
transition rates of a Markov network. Stationary
probabilities generally depend nonlinearly on these rates.
However, certain linear combinations, which we call stationary
invariants, remain unchanged. We show that perturbations redistributing probability along
$r$ fixed, independent directions in an $N$-state network
guarantee $N-r$ independent stationary invariants, including
normalization. These invariants follow from
probability balances with cancelling rate perturbations. As a consequence, 
every stationary probability can be expressed as an affine function
of $r$ suitably chosen reference probabilities. This mutual
multilinearity relation generalizes mutual linearity known for single
rate perturbations.
Under arbitrary time-dependent driving along the same directions,
these relations hold for time averages up to small boundary
corrections and exactly for time-periodic driving. We illustrate this for molecular motors, namely a chemomechanical kinesin
model, in which a varying ATP concentration results in a redistribution of probability
along two independent directions within in the network. Given the relevant rate constants,
we infer period-averaged net ATP consumption from forward and
backward step counts without knowing the ATP concentration
protocol or its period.} 

    
\maketitle
\section{Introduction}
Continuous-time Markov networks on a finite set of states are the canonical
description of small systems observed at a coarse level
\cite{VanKampen2007, Schnakenberg1976, Hill1989}. When fast microscopic
degrees of freedom relax much faster than transitions between a few
long-lived configurations, the dynamics reduces to random jumps between
discrete states with fixed rates. This describes chemomechanical cycles of
molecular motors \cite{Julicher1997, Kolomeisky2007, LiepeltLipowsky2007},
single enzymes \cite{English2006}, ion channels \cite{Colquhoun1981},
kinetic proofreading \cite{Hopfield1974, Lan2012}, and nanoscale conductors
\cite{Esposito2009}, and forms the backbone of stochastic thermodynamics,
which assigns heat, work, and entropy production to individual trajectories
\cite{Seifert2012, VandenBroeck2015, PelitiPigolotti2021}.

A central question is how the steady state changes when transition rates are
perturbed, for example through a concentration, a temperature, or a mechanical
load. Close to equilibrium the answer is given by the fluctuation--dissipation
theorem; far from equilibrium, the response also depends on the kinetics
\cite{Baiesi2009, Prost2009, SeifertSpeck2010, Maes2020}. Changes of kinetic
barriers alone can reshape the steady state \cite{Landauer1975}, and
thermodynamic bounds limit how sharply it responds \cite{Owen2020, Owen2023,
Dechant2020}. Since stationary probabilities are ratios of polynomials in the
rates \cite{KingAltman1956, Hill1966, Schnakenberg1976, Mirzaev2013}, finite
rate perturbations act nonlinearly and become increasingly difficult to analyze with increasing network size.

Remarkably, the steady state nevertheless obeys exact linear relations. When
the rate of a single transition varies, stationary probabilities obey pairwise
affine relations \cite{BebonSpeck2026, AslyamovEsposito2026Preprint},
and so do stationary currents \cite{Harunari2024, Khodabandehlou2025, Polettini2026}.
This mutual linearity holds arbitrarily far from equilibrium and for finite rate
changes. Its coefficients follow from network topology \cite{Harunari2024},
mean first-passage times \cite{Khodabandehlou2025}, and spanning-tree polynomials
\cite{Polettini2026}, and it extends to state and counting observables
\cite{BebonSpeck2026}. Algebraically, these relations rest on classical
perturbation theory \cite{Schweitzer1968, Meyer1975, Hunter1986} and rank-one
updates of matrix inverses \cite{ShermanMorrison1950, Hager1989}, which also
underlie recent exact static-response results
\cite{AslyamovEsposito2024Response, PhysRevLett.133.107103,
AslyamovEsposito2026Preprint}.

In most systems, however, not one but many transition rates change simultaneously. Symmetry makes
one external quantity enter several rates: the two heads of kinesin bind ATP
from the same solution \cite{LiepeltLipowsky2007}, the three catalytic sites of
F$_1$-ATPase compete for the same nucleotides \cite{Noji1997}, and the subunits
of an allosteric receptor bind the same ligand \cite{Monod1965}. A mechanical
load affects every transition involving a displacement \cite{Bell1978,
Julicher1997}, and local detailed balance ties forward and backward rates to the
same thermodynamic forces \cite{Maes2021LDB, Seifert2012}. For such multi-rate perturbations,
mutual multilinearity holds for currents \cite{DalCengio2025, Khodabandehlou2025},
and extensions exist to transient observables \cite{ZhengLu2026, VoitsSchwarz2026}
and chemical reaction networks \cite{HarunariFiusaPolettini2026Preprint}. External conditions also vary
in time: rates may be modulated periodically \cite{Astumian2007, Rahav2008,
Chernyak2008, Raz2016}, and concentrations drift or fluctuate. Whether exact
affine relations for the stationary probabilities survive when several rates change at once, possibly in time,
has remained an open question.

Here we consider rate perturbations that redistribute probability along $r$ fixed
directions in state space, possibly involving many rates and control parameters.
For an $N$-state network these directions guarantee $N-r$ independent linear
combinations of stationary probabilities that remain unchanged, including
normalization. Apart from normalization, they are probability-balance relations
in which the rate perturbations cancel, in analogy to conservation laws in chemical
reaction networks \cite{PolettiniEsposito2014, RaoEsposito2016}. These stationary invariants confine steady-state probabilities
to an affine subspace of dimension at most $r$ and yield mutual
multilinearity, reducing to mutual linearity for $r=1$.
Under arbitrary driving along the same directions, these relations
also hold for time-averaged probabilities \cite{Raz2016} up to
vanishing boundary corrections, and are exact for period averages
in a time-periodic steady state.
We illustrate this with a six-state kinesin model \cite{LiepeltLipowsky2007}, in which changes in ATP concentration redistribute probability along two independent directions ($r=2$). Under periodic ATP driving, the invariants
connect period-averaged net ATP consumption to observable motor
steps \cite{Visscher1999, Nishiyama2002, CarterCross2005}.
With known mechanical and chemical rate constants, long-time
step counts allow inference without knowing the ATP concentration
protocol or its period. Thus, stationary invariants enable inference of
hidden time-averaged quantities from observable fluxes in
partially observed networks
\cite{Seifert2019, vanDerMeerErtelSeifert2022, PhysRevX.12.041026,
doi:10.1073/pnas.2318333121}, including motor energetics inferred
from motility \cite{Ariga2018}.
\section{Continuous-time Markov networks}
\textit{General setting.} We consider a continuous-time Markov network on $N$ states with
time-dependent probabilities $\boldsymbol{p}(t)=(p_i(t))_{i=1}^N$,
$p_i(t)\in[0,1]$. The generator $\underline{\boldsymbol{Q}}=(Q_{ij})_{i,j=1}^{N}$
has off-diagonal entries $Q_{ij}\geq0$ giving the rate from state $j$ to
state $i$ for $i\neq j$. Its diagonal entries $Q_{ii}=-\sum_{j\neq i}Q_{ji}$ equal the negative total
escape rate from state $i$. The probabilities obey the master equation
\cite{Norris1997}
\begin{equation}
    \frac{\mathrm{d}\boldsymbol{p}(t)}{\mathrm{d}t}
    =\underline{\boldsymbol{Q}}\,\boldsymbol{p}(t),
\end{equation}
with normalized initial condition $\boldsymbol{1}^{\mathsf T}\boldsymbol{p}(0)=1$.
Since each column of the generator sums to zero,
$\boldsymbol{1}^{\mathsf T}\underline{\boldsymbol{Q}}=\boldsymbol{0}^{\mathsf T}$,
the normalization $\boldsymbol{1}^{\mathsf T}\boldsymbol{p}(t)=1$ holds for all $t\geq0$.
We assume throughout that the generator is irreducible, i.e., every state can be
reached directly or indirectly from every other state through transitions with positive rates
\cite{Norris1997}. The Perron--Frobenius theorem then guarantees a unique
stationary distribution $\boldsymbol{\pi}$ with strictly positive entries that obeys
\cite{Perron1907,Frobenius1912}
\begin{equation}
    \underline{\boldsymbol{Q}}\,\boldsymbol{\pi}=\boldsymbol{0},
    \qquad
    \boldsymbol{1}^{\mathsf T}\boldsymbol{\pi}=1.
\end{equation}

\begin{figure}
    \centering
    \includegraphics{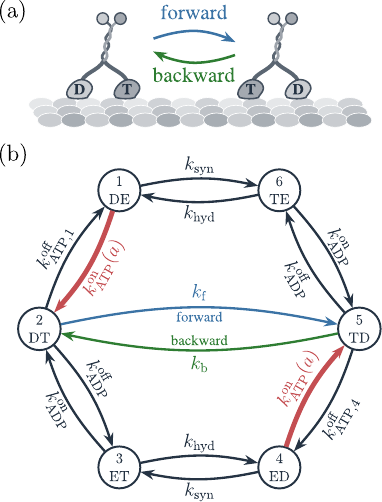}
    \caption{(a) Schematic representation of kinesin stepping along a
        microtubule. The separation of the kinesins is
not to scale with the 8-nm step length.
        (b) Corresponding six-state Markov network from
        Ref.~\cite{LiepeltLipowsky2007}.
        The letters E, T, and D denote an empty nucleotide-binding
        site, an ATP-bound state, and an ADP-bound state, respectively;
        each two-letter label specifies the nucleotide states of
        the two motor heads.
        Blue and green arrows denote forward ($2\to5$) and backward
        ($5\to2$) steps, respectively. Red arrows mark ATP-binding
        transitions, whose rates depend on the ATP concentration
        $a\equiv[$ATP$]$.}
    \label{Fig1}
\end{figure}

\textit{Example: kinesin.} We consider the chemomechanical cycle of
kinesin, a two-headed molecular motor that converts chemical energy from ATP
hydrolysis into motion along a microtubule 
as shown in Fig.~\ref{Fig1}(a) \cite{YildizEtAl2004}. Each head can be nucleotide-free ($\rm E$), ATP-bound ($\rm T$), or
ADP-bound ($\rm D$), giving $3^2$ chemical configurations. Following
Ref.~\cite{LiepeltLipowsky2007}, we reduce this description by omitting the
configurations $\rm EE$, $\rm TT$, and $\rm DD$, which yields the six-state network
as shown in Fig.~\ref{Fig1}(b) with states $\{1,2,3,4,5,6\}{=}\{\mathrm{DE},\mathrm{DT},\mathrm{ET},\mathrm{ED},\mathrm{TD},\mathrm{TE}\}$.
The two letters distinguish the leading and trailing heads. The outer ring of the network represents reversible chemical transitions:
nucleotide binding and release, and ATP hydrolysis and synthesis. Hydrolysis and
phosphate release are combined into a single transition ATP $\to$ ADP, whose reverse describes
phosphate uptake and ATP synthesis ADP $ \to$ ATP. These processes connect
$\mathrm{ET}\rightleftharpoons\mathrm{ED}$ and $\mathrm{TE}\rightleftharpoons\mathrm{DE}$.
The central connection $\mathrm{DT}\rightleftharpoons\mathrm{TD}$ is stepping along
the microtubule, which exchanges the leading and trailing heads. Two alternative stepping connections
are excluded: $\mathrm{ET}\rightleftharpoons\mathrm{TE}$, since stepping requires
detachment of a weakly attached, ADP-bound head, and
$\mathrm{DE}\rightleftharpoons\mathrm{ED}$, since competition with ATP binding would
predict a decrease in velocity at high ATP concentrations, contrary to observations
\cite{LiepeltLipowsky2007}. The retained transition $\mathrm{DT}\to\mathrm{TD}$ is a
forward step of $\ell=8\,\mathrm{nm}$ \cite{Svoboda1993}, and its reverse is a
backward step. The network thus supports forward and backward stepping cycles, each
hydrolyzing one ATP, and a dissipative chemical cycle along the outer ring that
hydrolyzes two ATP without net displacement.
\section{Time-independent perturbations}
\textit{General theory.} Let $\underline{\boldsymbol{Q}_0}$ denote an irreducible
reference generator with stationary distribution $\boldsymbol{\pi}_0$, such that
$\underline{\boldsymbol{Q}_0}\boldsymbol{\pi}_0=\boldsymbol{0}$. We perturb the
transition rates of the reference generator according to
\begin{equation}
    \underline{\boldsymbol{Q}_\theta}
    =\underline{\boldsymbol{Q}_0}
    +\underline{\Delta\boldsymbol{Q}_\theta}, \qquad
    \boldsymbol{1}^{\mathsf T}\underline{\Delta\boldsymbol{Q}_\theta}
    =\boldsymbol{0}^{\mathsf T},
    \label{dQrel}
\end{equation}
where $\theta$ denotes one or several control parameters and the second condition
preserves normalization. We restrict $\theta$ to the set $\Theta$ for which
$\underline{\boldsymbol{Q}_\theta}$ remains an irreducible generator, with unique
stationary distribution $\boldsymbol{\pi}_\theta$. To relate the stationary
distributions at different $\theta$, we separate the directions of the perturbation
from its magnitude. For each $\theta\in\Theta$, we write the perturbation as a sum
of $r$ outer products of $N$-component vectors \cite{PiziakOdell1999}:
\begin{equation}
    \underline{\Delta\boldsymbol{Q}_\theta}
    =\sum_{\alpha=1}^{r}\boldsymbol{u}^{(\alpha)}\bigl(\boldsymbol{v}_\theta^{(\alpha)}\bigr)^{\mathsf T},
    \qquad \boldsymbol{1}^{\mathsf T}\boldsymbol{u}^{(\alpha)}=0,
    \label{eqfullrank}
\end{equation}
with $\boldsymbol{u}^{(\alpha)},\boldsymbol{v}_\theta^{(\alpha)}\in\mathbb{R}^{N}$. The vectors
$\boldsymbol{u}^{(\alpha)}$ are linearly independent and remain fixed as $\theta$
varies. The zero-sum condition preserves normalization and limits the number of
independent directions to $N-1$, so $1\leq r\leq N-1$. Thus, $r$ is the number of
independent directions along which probability is transferred. Importantly, this number
does not represent the number of perturbed rates nor the number of control parameters.
The amplitudes $\boldsymbol{v}_\theta^{(\alpha)}$ depend on $\theta$ and need not be
linearly independent. Collecting these vectors as columns of two $N\times r$ matrices,
\begin{equation}
    \underline{\boldsymbol{U}}\equiv
    (\boldsymbol{u}^{(1)},\ldots,\boldsymbol{u}^{(r)}), \qquad
    \underline{\boldsymbol{V}_\theta}\equiv
    (\boldsymbol{v}_\theta^{(1)},\ldots,\boldsymbol{v}_\theta^{(r)}),
\end{equation}
gives the equivalent matrix representation\footnote{\label{fn:basis-independence}The
factorization is not unique. For any invertible
$\underline{\boldsymbol{S}}{\in}\mathbb{R}^{r\times r}$,
$\underline{\Delta\boldsymbol{Q}_\theta}
=(\underline{\boldsymbol{U}}\,\underline{\boldsymbol{S}})
(\underline{\boldsymbol{S}}^{-1}\underline{\boldsymbol{V}^{\mathsf T}_\theta})$,
and $\operatorname{rank}(\underline{\boldsymbol{U}}\,\underline{\boldsymbol{S}})=r$
with $\operatorname{col}(\underline{\boldsymbol{U}}\,\underline{\boldsymbol{S}})
=\operatorname{col}(\underline{\boldsymbol{U}})$. Therefore this transformation only changes
the basis of the perturbation subspace.}
\begin{equation}
    \underline{\Delta\boldsymbol{Q}_\theta}
    =\underline{\boldsymbol{U}\vphantom{\boldsymbol{V}^{\mathsf T}_\theta}}\,\underline{\boldsymbol{V}^{\mathsf T}_\theta},
    \qquad \boldsymbol{1}^{\mathsf T}\underline{\boldsymbol{U}}=\boldsymbol{0}^{\mathsf T}.
    \label{dQUV}
\end{equation}
Since the columns of $\underline{\boldsymbol{U}}$ are linearly
independent, the number $r$ of independent perturbation
directions is given by
$\operatorname{rank}(\underline{\boldsymbol{U}})=r$.
For any given $\theta$, the perturbation itself may have
lower rank, i.e.,
$\operatorname{rank}(\underline{\Delta\boldsymbol{Q}_\theta})
\leq r$.

\textit{Example: Perturbing the ATP concentration in kinesin.} The ATP-binding transitions
$\rm DE\to DT$ and $\rm ED\to TD$, shown in red in Fig.~\ref{Fig1}(b), have
rates proportional to the ATP concentration $a\equiv [$ATP$]$:
\begin{equation}
    k^{\mathrm{on}}_{\mathrm{ATP}}(a)=\kappa_{\mathrm{ATP}}\, a.
\end{equation}
Changing $a$ therefore perturbs the transition rates and, through them, the
stationary probabilities. Here the control parameter is $\theta=a$, and both
rates change at once because they share the same concentration. We take
$a_0\geq0$ as the reference concentration with reference generator $\underline{\boldsymbol{Q}}(a_0)$. Changing
$a_0$ to $a$ shifts both ATP-binding rates by $\kappa_{\mathrm{ATP}}(a-a_0)$. This perturbation can be written in the form given by Eq.~\eqref{dQUV}, i.e.,
$\underline{\boldsymbol{Q}}(a)=\underline{\boldsymbol{Q}}(a_0)
+\underline{\boldsymbol{U}\vphantom{\boldsymbol{V}^{\mathsf T}_a}}\,\underline{\boldsymbol{V}^{\mathsf T}_a}$, with
\begin{align}
\begin{split}
    \underline{\boldsymbol{U}}^{\mathsf T}
    &=
    \begin{pmatrix}
        -1&1&0&0&0&0\\
        0&0&0&-1&1&0
    \end{pmatrix},
    \\
    \underline{\boldsymbol{V}^{\mathsf T}_a}
    &=
    \kappa_{\mathrm{ATP}}(a-a_0)
    \begin{pmatrix}
        1&0&0&0&0&0\\
        0&0&0&1&0&0
    \end{pmatrix}.
    \label{kinesin-perturbation-factors}
    \end{split}
\end{align}
The two columns of $\underline{\boldsymbol{U}}$ are independent transfers of
probability, from state $1$ to state $2$ and from state $4$ to state $5$. The
rows of $\underline{\boldsymbol{V}^{\mathsf T}_a}$ assign the same rate change to
the two source states. Varying $a$ thus produces a rank-two perturbation
($r=2$) whenever $a\neq a_0$, although only one control parameter is varied.
\section{Stationary invariants}
\textit{General theory.} Let $\boldsymbol{h}=(h_1,\ldots,h_N)^{\mathsf T}$ be a state
observable, with components independent of $\theta$ and
$\boldsymbol{h}\neq\boldsymbol{0}$. We call $\boldsymbol{h}$ a stationary invariant if its
stationary average remains unchanged as $\theta$ varies within $\Theta$, i.e.,
\begin{equation}
    \boldsymbol{h}^{\mathsf T}
    (\boldsymbol{\pi}_\theta-\boldsymbol{\pi}_0)=0,  \qquad
    \theta\in\Theta.
    \label{defh}
\end{equation}
A trivial example is $\boldsymbol{h}=\boldsymbol{1}$, since both stationary
distributions are normalized. To find nontrivial invariants, we subtract
$\underline{\boldsymbol{Q}_0}\boldsymbol{\pi}_0=\boldsymbol{0}$ from
$\underline{\boldsymbol{Q}_\theta}\boldsymbol{\pi}_\theta=\boldsymbol{0}$ and use
Eqs.~\eqref{dQrel} and \eqref{dQUV}, which gives
\begin{equation}
    \underline{\boldsymbol{Q}_0\vphantom{\boldsymbol{V}_\theta}}(\boldsymbol{\pi}_\theta-\boldsymbol{\pi}_0)
    =-\underline{\boldsymbol{U}\vphantom{\boldsymbol{V}^{\mathsf T}_\theta}}\,
      \underline{\boldsymbol{V}^{\mathsf T}_\theta}\,\boldsymbol{\pi}_\theta.
    \label{stationary-difference}
\end{equation}
On the left, the fixed reference generator acts on the change in the stationary
distribution. On the right, the dependence on $\theta$ enters through the amplitudes
$\underline{\boldsymbol{V}^{\mathsf T}_\theta}\,\boldsymbol{\pi}_\theta$, multiplied by
the fixed directions $\underline{\boldsymbol{U}}$. The right-hand side therefore
vanishes after multiplication from the left by any vector $\boldsymbol{x}$
orthogonal to all directions\footnote{Under the change of basis
$\underline{\boldsymbol{U}}\mapsto\underline{\boldsymbol{U}}\,\underline{\boldsymbol{S}}$
described in footnote~\ref{fn:basis-independence}, the equations
$\boldsymbol{x}^{\mathsf T}\underline{\boldsymbol{U}}=\boldsymbol{0}^{\mathsf T}$ and
$\boldsymbol{x}^{\mathsf T}\underline{\boldsymbol{U}}\underline{\boldsymbol{S}}=\boldsymbol{0}^{\mathsf T}$
have the same solutions because $\underline{\boldsymbol{S}}$ is invertible. A given
$\boldsymbol{x}$ therefore yields the same invariant $\boldsymbol{h}$ in either basis.}, i.e.,
\begin{equation}
    \boldsymbol{x}^{\mathsf T}\underline{\boldsymbol{U}}=\boldsymbol{0}^{\mathsf T}.
    \label{kernelu}
\end{equation}
For such $\boldsymbol{x}$, Eq.~\eqref{stationary-difference} gives
$\boldsymbol{x}^{\mathsf T}\underline{\boldsymbol{Q}_0}(\boldsymbol{\pi}_\theta-\boldsymbol{\pi}_0)=-\boldsymbol{x}^{\mathsf T}\underline{\boldsymbol{U}\vphantom{\boldsymbol{V}^{\mathsf T}_\theta}}\,
      \underline{\boldsymbol{V}^{\mathsf T}_\theta}\,\boldsymbol{\pi}_\theta=0$
for all $\theta\in\Theta$. Comparing with Eq.~\eqref{defh}, we can read off the
stationary invariant
\begin{equation}
    \boldsymbol{h}
    \equiv \underline{\boldsymbol{Q}^{\mathsf T}_0}\, \boldsymbol{x}
    = \underline{\boldsymbol{Q}^{\mathsf T}_\theta}\,\boldsymbol{x},
    \label{hfromx}
\end{equation}
where the second equality follows from Eqs.~\eqref{dQUV} and~\eqref{kernelu}, since
$\underline{\Delta\boldsymbol{Q}^{\mathsf T}_\theta}\,\boldsymbol{x}
=\underline{\boldsymbol{V}_\theta}\,\underline{\boldsymbol{U}\vphantom{\boldsymbol{V}_\theta}}^{\mathsf T}\boldsymbol{x}=\boldsymbol{0}$.
Moreover, the stationary mean of these invariants vanishes,
\begin{equation}
    \boldsymbol{h}^{\mathsf T}\boldsymbol{\pi}_0
    \stackrel{\eqref{hfromx}}{=}\boldsymbol{x}^{\mathsf T}\underline{\boldsymbol{Q}_0}\,
      \boldsymbol{\pi}_0=0, \qquad
    \boldsymbol{h}^{\mathsf T}\boldsymbol{\pi}_\theta
    \stackrel{\eqref{hfromx}}{=}\boldsymbol{x}^{\mathsf T}\underline{\boldsymbol{Q}_\theta}\,
      \boldsymbol{\pi}_\theta=0.
\end{equation}
Physically, $\boldsymbol{x}^{\mathsf T}\underline{\boldsymbol{Q}_0}\,\boldsymbol{\pi}$ is a
weighted sum of stationary probability fluxes. In the probability balances selected by
Eq.~\eqref{kernelu}, the rate perturbations cancel.\footnote{Stationary
invariants are analogous to conserved combinations of species concentrations in
chemical reaction networks \cite{PolettiniEsposito2014,RaoEsposito2016,NiehoffVossThiele2026}.
In a closed, well-mixed network at fixed volume, the concentration vector obeys
$\dot{\boldsymbol{z}}=\underline{\boldsymbol{\nu}}\,\boldsymbol{J}(\boldsymbol{z})$,
where each column of the stoichiometric matrix $\underline{\boldsymbol{\nu}}$ records
the net change in species amounts per reaction event and $\boldsymbol{J}$ contains
the corresponding net reaction fluxes. Thus, if $\boldsymbol{\ell}^{\mathsf T}\underline{\boldsymbol{\nu}}
=\boldsymbol{0}^{\mathsf T}$, the concentration combination
$\boldsymbol{\ell}^{\mathsf T}\boldsymbol{z}(t)$ is constant in time. Similarly, if
$\boldsymbol{x}^{\mathsf T}\underline{\boldsymbol{U}}=\boldsymbol{0}^{\mathsf T}$, the stationary mean of
$\boldsymbol{h}=\underline{\boldsymbol{Q}^{\mathsf T}_0}\boldsymbol{x}$ is constant as
$\theta$ varies.}

 \textit{Counting the stationary invariants.} To count the number of independent invariants, we
determine the dimension of $\ker(\underline{\boldsymbol{U}}^{\mathsf T})$. First recall that
$\operatorname{rank}(\underline{\boldsymbol{U}}^{\mathsf T})=\operatorname{rank}(\underline{\boldsymbol{U}})=r$.
The rank--nullity theorem, which states that the rank and nullity of a linear map sum
to the dimension of its domain \cite{HornJohnson2013}, applied to
$\underline{\boldsymbol{U}}^{\mathsf T}:\mathbb{R}^{N}\to\mathbb{R}^{r}$, then gives
\begin{equation}
    \dim\ker(\underline{\boldsymbol{U}}^{\mathsf T})=N-r.
\end{equation}
Not every vector in this kernel yields a nonzero invariant. The constant vector
$\boldsymbol{1}$ lies in the kernel, because $\boldsymbol{1}^{\mathsf T}\boldsymbol{u}^{(\alpha)}=0$
(see Eq.~\eqref{eqfullrank}), but it is mapped to $\boldsymbol{h}=\underline{\boldsymbol{Q}^{\mathsf T}_0}\,\boldsymbol{1}=\boldsymbol{0}$.
Excluding this trivial case leaves $N-r-1$ linearly
independent invariants. Normalization is not included in these invariants: if
$\boldsymbol{1}=\underline{\boldsymbol{Q}^{\mathsf T}_0}\,\boldsymbol{y}$ for some
$\boldsymbol{y}$, then $1=\boldsymbol{1}^{\mathsf T}\boldsymbol{\pi}_0
=\boldsymbol{y}^{\mathsf T}\underline{\boldsymbol{Q}_0}\boldsymbol{\pi}_0=0$, which is a contradiction.
Together with normalization, the fixed directions therefore guarantee $N-r$ independent
stationary invariants. These depend only on $\underline{\boldsymbol{Q}_0}$ and
$\underline{\boldsymbol{U}}$, and hold for every choice of the amplitudes
$\underline{\boldsymbol{V}_\theta}$. 
 A particular family of perturbations can have
additional invariants, for instance when $\underline{\boldsymbol{V}_\theta}$ is simply zero. 

\textit{Example: kinesin.} For the kinesin network with varying ATP concentration,
$N=6$ and $r=2$, so there are $N-r=4$ stationary invariants, including
normalization. To find the other three, we determine the kernel of
$\underline{\boldsymbol{U}}^{\mathsf T}$. By Eq.~\eqref{kinesin-perturbation-factors},
a vector $\boldsymbol{x}$ lies in this kernel exactly when $x_1=x_2$ and $x_4=x_5$, so
\begin{equation}
\begin{split}
    \ker(\underline{\boldsymbol{U}}^{\mathsf T})
    = \operatorname{span}\bigl\{
        &\boldsymbol{1},\,
        (0,0,0,1,1,0)^{\mathsf T},\\
        &(0,0,1,0,0,0)^{\mathsf T},\,
        (0,0,0,0,0,1)^{\mathsf T}
    \bigr\}.
\end{split}
\end{equation}
Applying Eq.~\eqref{hfromx} to the three nonconstant vectors in this order, and
including normalization, gives the four invariants
\begin{align}
\begin{split}
    \boldsymbol{h}^{(1)}
    &=\mathbf{1},\\
    \boldsymbol{h}^{(2)}
    &=\bigl(0,\,k_{\mathrm f},\,k_{\mathrm{hyd}},\,
        -k_{\mathrm{syn}},\,
        -k_{\mathrm{ADP}}^{\mathrm{off}}-k_{\mathrm b},\,
        k_{\mathrm{ADP}}^{\mathrm{on}}\bigr)^{\mathsf T},\\
    \boldsymbol{h}^{(3)}
    &=\bigl(0,\,k_{\mathrm{ADP}}^{\mathrm{off}},\,
        -k_{\mathrm{ADP}}^{\mathrm{on}}-k_{\mathrm{hyd}},\,k_{\mathrm{syn}},\,0,\,0\bigr)^{\mathsf T},\\
    \boldsymbol{h}^{(4)}
    &=\bigl(k_{\mathrm{syn}},\,0,\,0,\,0,\,
        k_{\mathrm{ADP}}^{\mathrm{off}},\,-k_{\mathrm{ADP}}^{\mathrm{on}}-k_{\mathrm{hyd}}\bigr)^{\mathsf T}.
\end{split}
\end{align}
For every ATP concentration $a$, these satisfy $(\boldsymbol{h}^{(1)})^{\mathsf T}\boldsymbol{\pi}(a)=1$
and $(\boldsymbol{h}^{(i)})^{\mathsf T}\boldsymbol{\pi}(a)=0$ for $i=2,3,4$. The first is
normalization. The other three express Kirchhoff's current law for the pair $\{4,5\}$,
for state $3$, and for state $6$, respectively \cite{Schnakenberg1976}. For the pair
$\{4,5\}$, the internal ATP-binding and ATP-release fluxes cancel, so only the net
probability flux across its boundary remains. A fifth balance, for the pair $\{1,2\}$,
is also a stationary invariant, but it is not independent since it equals
$\boldsymbol{h}=-\boldsymbol{h}^{(2)}-\boldsymbol{h}^{(3)}-\boldsymbol{h}^{(4)}$.
\subsection{Mutual multilinearity of stationary probabilities}
The stationary invariants of the previous section can be collected as the rows
of $\underline{\boldsymbol{H}}\in\mathbb{R}^{(N-r)\times N}$, with
$\boldsymbol{h}^{(1)}=\boldsymbol{1}$ for normalization. Since the remaining
invariants have zero stationary mean, the invariant equations can be written as
\begin{equation}
    \underline{\boldsymbol{H}}\,\boldsymbol{\pi}_\theta=(1,0,\ldots,0)^{\mathsf T}.
    \label{linsys}
\end{equation}
This is an underdetermined system of $N-r$ independent equations for the $N$
components of $\boldsymbol{\pi}_\theta$. We can therefore choose $r$ reference
states $J\equiv\{j_1,\ldots,j_r\}$ whose probabilities determine all others, and
solving Eq.~\eqref{linsys} expresses each non-reference probability as an affine
function of the reference probabilities,
\begin{equation}
    \pi_{\theta,i}=a_{iJ}+\sum_{k=1}^{r}b_{ij_k}\,\pi_{\theta,j_k},
   \quad \theta\in\Theta.
    \label{mutual-multlinearity}
\end{equation}
The offsets $a_{iJ}$ and slopes $b_{ij_k}$ do not depend on $\theta$, because
$\underline{\boldsymbol{H}}$ and the right-hand side of Eq.~\eqref{linsys} are fixed.
We call Eq.~\eqref{mutual-multlinearity} \emph{mutual multilinearity} of
stationary probabilities, by analogy with the affine relations among stationary
currents for multi-edge perturbations
\cite{Khodabandehlou2025, DalCengio2025, Polettini2026}. For $r=1$, a single reference state $j$ suffices and Eq.~\eqref{mutual-multlinearity}
reduces to $\pi_{\theta,i}=a_{ij}+b_{ij}\pi_{\theta,j}$ for $i\neq j$. Thus, as the rates
vary, a plot of any stationary probability against the reference probability lies on a
straight line. This is the mutual linearity of \cite{BebonSpeck2026},
which therefore holds for any perturbation along a single fixed direction, even when several edges change together. For $r=N-1$, normalization is the only invariant in
Eq.~\eqref{linsys}, resulting in the trivial relation
$\pi_{\theta,i}=1-\sum_{k\neq i}\pi_{\theta,k}$.
\section{Time-dependent perturbations}
So far the control parameters have been fixed. In many situations, however, they
change in time: rates are modulated periodically, as in stochastic pumps and
periodically driven molecular machines \cite{Astumian2007, Rahav2008, Chernyak2008,
Raz2016}, or follow finite-time protocols \cite{Jarzynski1997, Crooks1999, Seifert2005,
Schmiedl2007, Sivak2012}. We let the control parameters depend on time,
$\theta(t)\in\Theta$, so that
\begin{equation}
    \underline{\boldsymbol{Q}_{\theta(t)}}
    = \underline{\boldsymbol{Q}_0} + \underline{\boldsymbol{U}\vphantom{\boldsymbol{V}_{\theta(t)}}}\,\underline{\boldsymbol{V}^{\mathsf T}_{\theta(t)}}
\end{equation}
and the probabilities obey
\begin{equation}
    \frac{\mathrm{d}\boldsymbol{p}(t)}{\mathrm{d}t}=\underline{\boldsymbol{Q}_{\theta(t)}}\,\boldsymbol{p}(t),
    \label{master_t}
\end{equation}
which does not necessarily have a stationary solution.
The directions $\underline{\boldsymbol{U}}$ stay fixed; only the amplitudes change. Let
$\boldsymbol{x}\in\ker(\underline{\boldsymbol{U}}^{\mathsf T})$ and
$\boldsymbol{h}=\underline{\boldsymbol{Q}^{\mathsf T}_0}\,\boldsymbol{x}$ be the corresponding invariant.
Because $\underline{\boldsymbol{U}}^{\mathsf T}\boldsymbol{x}=\boldsymbol{0}$, the stationary invariant can also be written as
$\boldsymbol{h}=\underline{\boldsymbol{Q}^{\mathsf T}_{\theta(t)}}\,\boldsymbol{x}$, so
\begin{equation}
    \boldsymbol{h}^{\mathsf T}\boldsymbol{p}(t)
    =\boldsymbol{x}^{\mathsf T}\underline{\boldsymbol{Q}_{\theta(t)}}\,\boldsymbol{p}(t)
    \stackrel{\eqref{master_t}}{=}\frac{\mathrm{d}}{\mathrm{d}t}\bigl[\boldsymbol{x}^{\mathsf T}\boldsymbol{p}(t)\bigr].
    \label{key_identity}
\end{equation}
The mean of $\boldsymbol{h}$ is thus the rate of change of the mean of $\boldsymbol{x}$, for every
protocol. For constant $\theta$, the left-hand side vanishes in the stationary state, which
recovers $\boldsymbol{h}^{\mathsf T}\boldsymbol{\pi}_\theta=0$.
\begin{figure}
    \centering
    \includegraphics{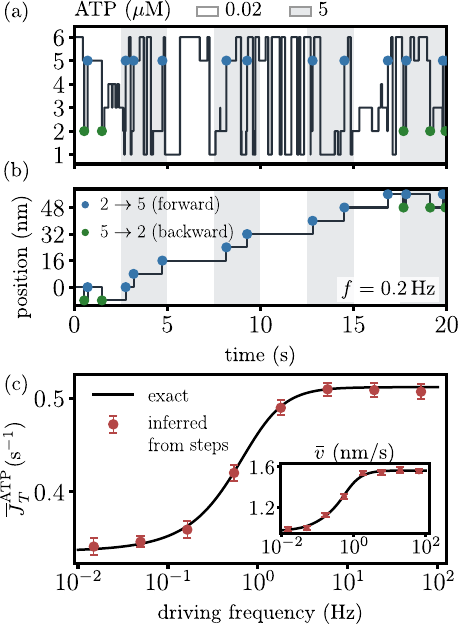}
    \caption{
    Inference of period-averaged net ATP consumption from observable
    motor steps under periodic driving.
    (a) Stochastic trajectory of the six-state kinesin model with
    ATP concentration switching as a square wave between
    $0.02\,\mu\mathrm{M}$ and $5\,\mu\mathrm{M}$. Gray shading indicates
    high-concentration intervals.
    Blue and green markers indicate forward ($2\to5$) and backward
    ($5\to2$) motor steps, respectively, and mark the state
    immediately after each step.
    (b) Corresponding motor position. Forward and backward steps
    displace the motor by $+8\,\mathrm{nm}$ and $-8\,\mathrm{nm}$,
    respectively. Chemical transitions leave the position unchanged.
    Panels (a) and (b) use a driving frequency of $0.2\,\mathrm{Hz}$.
    (c) Period-averaged net ATP-consumption rate
    $\overline{J}_{\mathrm{ATP}}$ as a function of driving frequency,
    with the same low and high ATP concentrations as in (a).
    The inset shows the period-averaged kinesin velocity
    $\bar v$ in $\mathrm{nm}\,\mathrm{s}^{-1}$.
    Black curves give the exact results in the time-periodic
    steady state.
    Red markers show mean estimates inferred from forward and
    backward step counts in $400$ independent simulations,
    each of duration $T_{\rm obs}=4000\,\mathrm{s}$.
    Error bars indicate $95\%$ confidence intervals for the mean.
    All panels use $k_{\mathrm{ATP},1}^{\mathrm{off}}=k_{\mathrm b}=1$,
    $k_{\mathrm{ATP},4}^{\mathrm{off}}=1/16$,
    $k_{\mathrm{ADP}}^{\mathrm{on}}=k_{\mathrm{syn}}=2$,
    $k_{\mathrm{ADP}}^{\mathrm{off}}=k_{\mathrm{hyd}}=3$,
    and $k_{\mathrm f}=4$, with all listed rates in $\mathrm{s}^{-1}$.
    ATP concentrations are expressed in micromolar units, with
    $\kappa_{\mathrm{ATP}}=1\,\mu\mathrm{M}^{-1}\mathrm{s}^{-1}$.
}
    \label{Fig2}
\end{figure}
\subsection{Mutual multilinearity of time-averaged probabilities}
Instantaneous probabilities are rarely resolved in
experiments. Instead, one measures quantities accumulated over a time window $[0,T]$. We define the time-averaged probability \cite{Raz2016}
\begin{equation}
    \bar{\boldsymbol{p}}_T\equiv \frac{1}{T}\int_0^T\boldsymbol{p}(t)\,\mathrm{d}t.
\end{equation}
Integrating
Eq.~\eqref{key_identity} gives
\begin{equation}
    \boldsymbol{h}^{\mathsf T}\bar{\boldsymbol{p}}_T
    =\frac{\boldsymbol{x}^{\mathsf T}\boldsymbol{p}(T)-\boldsymbol{x}^{\mathsf T}\boldsymbol{p}(0)}{T}.
    \label{hpbar}
\end{equation}
Since $\boldsymbol{x}^{\mathsf T}\boldsymbol{p}$ lies between the smallest and largest entry of $\boldsymbol{x}$
at all times, the right-hand side is bounded by $(x_{\max}-x_{\min})/T$ for any protocol and
initial condition, which goes to $0$ for $T\rightarrow \infty$. Hence the time-averaged distribution satisfies Eq.~\eqref{linsys} up to $\mathcal{O}(1/T)$, and by extension also the mutual multilinearity relations 
\begin{equation}
    \bar{p}_{T,i}=a_{iJ}+\sum_{k=1}^{r}b_{ij_k}\bar{p}_{T,j_k}+\mathcal{O}\left(1/T\right),
    \qquad  \theta(t)\in\Theta,
    \label{MML_timeavg}
\end{equation}
with the same coefficients as in the stationary case.
For a protocol of period $T$, the time-periodic steady state
satisfies
$\boldsymbol{p}^{\mathrm{ps}}(t+T)=\boldsymbol{p}^{\mathrm{ps}}(t)$,
so the boundary terms in Eq.~\eqref{hpbar} cancel over
one period. Thus, 
$\boldsymbol{h}^{\mathsf T}\bar{\boldsymbol{p}}^{\mathrm{ps}}_T=0$,
and the mutual multilinearity relations hold exactly for
the period-averaged probabilities.

\textit{Example: kinesin under periodic ATP driving.}
We consider the six-state kinesin model in Fig.~\ref{Fig1}(b)
with an ATP concentration $a(t+T)=a(t)$ and focus on its
time-periodic steady state. Since $r=2$, all period-averaged probabilities in the
time-periodic steady state can be expressed in terms of
two reference states.
We choose states $2$ and $5$ because they directly precede
the forward and backward motor steps.
Since the mechanical rates are time-independent, the
period-averaged step fluxes are
\begin{equation}
\begin{aligned}
    \overline{\mathcal{J}}^+_{T}
    &\equiv \frac{k_{\mathrm f}}{T}
    \int_0^T p^{\rm ps}_2(t)\,{\rm d}t
    =k_{\mathrm f}\bar{p}^{\rm ps}_{T,2}, \\
    \overline{\mathcal{J}}^-_{T}
    &\equiv \frac{k_{\mathrm b}}{T}
    \int_0^T p^{\rm ps}_5(t)\,{\rm d}t
    =k_{\mathrm b}\bar{p}^{\rm ps}_{T,5}.
    \label{stepflux}
\end{aligned}
\end{equation}
These fluxes can be estimated experimentally by counting
forward and backward steps per unit time.
The period-averaged net ATP-consumption rate in the
time-periodic steady state is
\begin{equation}
    \overline{J}^{\mathrm{ATP}}_{T}
    \equiv
    k_{\mathrm{hyd}}[\bar p^{\rm ps}_{T,3}+\bar p^{\rm ps}_{T,6}]
    -k_{\mathrm{syn}}[\bar p^{\rm ps}_{T,1}+\bar p^{\rm ps}_{T,4}].
    \label{Jdef}
\end{equation}
Neither reference-state probability appears directly in
this expression, since states $2$ and $5$ participate in
no hydrolysis or synthesis transition.
Nevertheless, the mutual multilinearity relations
\eqref{MML_timeavg} express the probabilities in
Eq.~\eqref{Jdef} in terms of
$\bar p^{\rm ps}_{T,2}$ and $\bar p^{\rm ps}_{T,5}$.
Substituting the corresponding step fluxes \eqref{stepflux} gives
\begin{equation}
    \overline{J}^{\mathrm{ATP}}_{T}
    =
    \frac{\gamma}{\Lambda}
    \left(
        \frac{\overline{\mathcal{J}}^+_{T}}{k_{\mathrm f}}
        +\frac{\overline{\mathcal{J}}^-_{T}}{k_{\mathrm b}}
    \right)
    -\frac{k_{\mathrm{syn}}k_{\mathrm{ADP}}^{\mathrm{on}}}{\Lambda},
    \label{Jaest}
\end{equation}
where
$\gamma\equiv
k_{\mathrm{ADP}}^{\mathrm{off}}
(k_{\mathrm{hyd}}+k_{\mathrm{syn}})
+k_{\mathrm{syn}}k_{\mathrm{ADP}}^{\mathrm{on}}$
and
$\Lambda\equiv
k_{\mathrm{ADP}}^{\mathrm{on}}
+k_{\mathrm{hyd}}+k_{\mathrm{syn}}$.
Thus, for known rate parameters, the period-averaged step
fluxes determine the period-averaged net ATP consumption
without requiring the ATP-binding or ATP-release rates. In particular, ATP consumption can be inferred even at
stall, where the mean velocity vanishes but forward and
backward steps continue to occur.
Equation~\eqref{Jaest} is exact at any driving frequency,
since the boundary terms vanish over a complete period
in the time-periodic steady state.
In practice, an observation window spanning many driving
periods allows inference from step counts without knowing
the period $T$.\footnote{For a window of duration $T_{\mathrm{obs}}$ that does not
span an integer number of periods, incomplete periods
introduce a correction of order
$\mathcal{O}(1/T_{\mathrm{obs}})$.}

Figure~\ref{Fig2} illustrates this inference for an ATP concentration
that alternates every half-period between $0.02\,\mu\mathrm{M}$ and
$5\,\mu\mathrm{M}$. Panels (a) and (b) show a simulated trajectory
and the corresponding motor position at $0.2\,\mathrm{Hz}$, with
high-ATP intervals shaded in gray. Only the mechanical transitions
$2\rightleftharpoons5$ displace the motor, by $\pm8\,\mathrm{nm}$.
At each driving frequency, we generate $400$ independent trajectories
of duration $T_{\rm obs}=4000\,\mathrm{s}$. For each trajectory, we
estimate the directional step fluxes as
$\overline{\mathcal{J}}^\pm_T\approx N_\pm/T_{\rm obs}$ from the
forward and backward step counts $N_\pm$ and infer the net
ATP-consumption rate using Eq.~\eqref{Jaest}. Although the mean ATP concentration is fixed, Fig.~\ref{Fig2}(c)
shows that the period-averaged net ATP-consumption rate rises by
about $50\%$, from $0.34$ to $0.51\,\mathrm{s}^{-1}$, as the driving
frequency increases from $0.01$ to $100\,\mathrm{Hz}$. The rates
inferred from motor steps reproduce this increase and agree with
the exact result. Error bars indicate $95\%$ confidence intervals for
the mean. The inset shows the corresponding period-averaged velocity
$\bar v=(8\,\mathrm{nm})(\overline{\mathcal{J}}^+_T-
\overline{\mathcal{J}}^-_T)$.
\section{Conclusion}
We have shown that when an $N$-state Markov network is perturbed
along $r$ fixed, linearly independent directions, there exist
$N-r$ independent stationary invariants. One corresponds to
normalization. The remaining $N-r-1$ follow from probability
balances in which the rate perturbations cancel. Together, these
invariants imply that every stationary probability is an affine
function of $r$ suitably chosen reference probabilities. This explains mutual linearity
for $r=1$ and its generalization to mutual multilinearity for
$r>1$. Under time-dependent driving along the same directions,
the probabilities averaged over a time window of length
$T$ obey the same relations up to a correction
of order $1/T$. In the time-periodic steady state,
the relations hold exactly when averaged over one period.
We demonstrated this general result for the six-state kinesin model
under periodic ATP driving, where the invariants connect
period-averaged net ATP consumption to observable motor steps.
Given the fixed rate parameters, forward and backward step
counts over a sufficiently long observation window suffice
to infer this hidden chemical flux without knowing the ATP
concentration protocol or its period.
Our results identify invariant combinations of probabilities
for prescribed directions of rate variation. This suggests
an inverse problem: given an observable, which directions
of rate perturbations preserve its stationary mean?
Such a characterization could identify how rates in a
biochemical network can be regulated while keeping a
selected output fixed.
\section{Data availability}
The data underlying this article will be made openly available
on Zenodo upon publication.
\section{Acknowledgments}
We thank Florian Voss for fruitful discussions. We used ChatGPT (OpenAI) to assist with text revision and the kinesin illustration in Fig.~\ref{Fig1}(a). We reviewed all AI-assisted material and take full responsibility for this work.

\end{document}